\documentclass[9pt]{IEEEtran}
\IEEEoverridecommandlockouts
\usepackage{cite}
\usepackage{amsmath,amssymb,amsfonts}
\usepackage{graphicx}
\usepackage{textcomp}
\usepackage{amsmath}
\usepackage{booktabs} 
\usepackage[skip=2pt,font=scriptsize]{caption}
\usepackage{multirow}
\usepackage{array}
\usepackage{placeins}
\usepackage{hyperref}       
\usepackage{url}            
\usepackage{booktabs}       
\usepackage{amsfonts}       
\usepackage{nicefrac}       
\usepackage{microtype}      
\usepackage{xcolor}         
\usepackage{algorithm}
\usepackage{algpseudocode}
\usepackage{amsmath}

\usepackage{tikz}
\usepackage{quantikz}

\usepackage{orcidlink}
\usepackage{comment}
\usepackage{amssymb}
\usepackage{braket}
\usepackage{stfloats}
\usepackage[table]{xcolor}
\definecolor{lightyellow}{RGB}{255,249,218}

\def\BibTeX{{\rm B\kern-.05em{\sc i\kern-.025em b}\kern-.08em
    T\kern-.1667em\lower.7ex\hbox{E}\kern-.125emX}}
\begin{document}
\bstctlcite{bstctl:etal, bstctl:nodash, bstctl:simpurl}

\title{Learning What to Measure: Cost-Aware RL-Guided Readout Selection for Hybrid Quantum Neural Networks}

\author{\IEEEauthorblockN{Saim Rehman\textsuperscript{1,2}, Nouhaila Innan\textsuperscript{1,2}, Muhammad Shafique\textsuperscript{1,2}\\
\IEEEauthorblockA{
\textsuperscript{1}eBRAIN Lab, Division of Engineering, New York University Abu Dhabi (NYUAD), Abu Dhabi, UAE\\
\textsuperscript{2}Center for Quantum and Topological Systems (CQTS), NYUAD Research Institute, NYUAD, Abu Dhabi, UAE\\
sr7849@nyu.edu, nouhaila.innan@nyu.edu, muhammad.shafique@nyu.edu\\
}}}

\maketitle
\thispagestyle{empty}
\pagestyle{empty}
\begin{abstract}
Hybrid quantum neural networks (HQNNs) commonly use fixed Pauli-$Z$
readouts, although the measured observables determine which quantum-state
properties are supplied to the classical prediction head. We formulate
readout selection as a cost-aware sequential design problem. A reinforcement learning approach based on a deep
Q-network constructs a readout through masked
addition, removal, and termination actions
over single-qubit Pauli observables and ring-neighbor correlations. Candidate
models are trained using exact expectation values and ranked by finite-shot
validation accuracy penalized by observable count, qubit-wise-commuting
measurement settings, and shot executions. Across fixed readouts, test accuracy
varies by 49.53 percentage points on Fashion-MNIST and 28.54 points on
Ants\&Bees, with the eight-qubit, depth-three HQNN architecture, training
protocol, and shot budget held fixed. Compared with random search, the
DQN-selected readouts reduce measurement settings and shot executions by
33.3\% and normalized measurement cost by approximately 31.0\%, while
retaining 97.0\% and 96.0\% of random-search accuracy on Fashion-MNIST and
Ants\&Bees, respectively. Evaluation across shot budgets, circuit
configurations, and simulated noise further shows that preferred readouts
depend on the dataset and operating condition. These results establish
measurement readout as an explicit accuracy--cost design variable for HQNNs.
\end{abstract}


\vspace{-0.5cm}
\section{Introduction}

The quantum circuit is not the final interface of a hybrid quantum neural
network (HQNN). Before a classical predictor can use the quantum state, that state must be converted into a finite set of measured expectation values.
This readout layer determines which quantum information reaches the classifier and how many measurement settings and circuit executions are required. It therefore affects both predictive performance and deployment cost.

HQNNs combine classical feature processing with parameterized quantum circuits and classical prediction heads~\cite{benedetti2019parameterized}.
In quantum transfer learning, a pretrained classical backbone commonly
compresses high-dimensional inputs before quantum
processing~\cite{mari2020transfer}. Prior design-automation research has
examined gates, ansatz blocks, circuit depth, entanglement patterns, and
qubit mappings~\cite{quantumnas}. A common HQNN readout, however, remains
fixed to single-qubit Pauli-$Z$ expectations. This convention may fail to expose information encoded along other Pauli axes or in qubit correlations
to the classical prediction head. Optimizing gates and entanglement while leaving the readout fixed can improve the generated quantum state without
improving the features accessible to the classical predictor. Measurement is therefore not a passive final step; it is a co-design variable that
couples quantum-feature accessibility with finite-shot execution cost.

Readout design introduces a resource trade-off. Measuring more observables may expose additional quantum features, but incompatible Pauli
operators require separate basis settings. Under finite-shot execution, each additional setting increases the number of circuit runs per input.
Qubit-wise commuting (QWC) observables can share a measurement basis, making observable selection and measurement grouping coupled design decisions \cite{crawford,verteletskyi2019measurement}. Existing work has examined the effect of measurement observables on QNN behavior~\cite{nrqnn}, but does not
address sequential construction of a cost-penalized Pauli readout for an otherwise fixed HQNN.

We formulate HQNN readout selection as a resource-aware design-space exploration problem. The feature extractor, encoding, variational quantum circuit,
connectivity, and classifier structure remain fixed during search. For eight qubits, the observable universe contains 48 candidates, making repeated
training over all admissible subsets computationally prohibitive. A deep Q-network (DQN)~\cite{dqn} therefore constructs the readout through
observable-level ADD, REMOVE, and STOP actions over single-qubit Pauli operators and ring-neighbor Pauli correlations. Each candidate is trained
using exact expectation values and evaluated under finite shots. The reward combines validation accuracy with observable count, QWC measurement settings,
and shot executions. Caching avoids repeated training of previously evaluated readouts, and the best validation objective is retained independently of the final search state.

\paragraph{Research Questions}
We study how readout selection affects predictive performance and measurement
demand (RQ1), what accuracy--cost trade-offs automated search can achieve
(RQ2), and how selected readouts respond to deployment shot budget (RQ3),
HQNN configuration (RQ4), and noise (RQ5).

The experiments show that readout choice is a fundamental HQNN design
variable. Across fixed readouts, changing only the measured observables
produces accuracy ranges of 49.53 percentage points on Fashion-MNIST and
28.54 points on Ants\&Bees. No fixed readout dominates both datasets:
$Z+ZZ$ leads on Fashion-MNIST using one measurement setting, whereas $XYZ$
leads on Ants\&Bees using three settings. Relative to random search, the DQN
selects readouts with 33.3\% fewer shot executions and 31.0\% lower normalized
measurement cost, at accuracy reductions of 2.27 and 3.70 percentage points.
Relative to upper confidence bound (UCB), it reduces cost by 33.7--34.9\%, while accuracy changes by
$+0.67$ and $-0.87$ points. Additional studies show that readout-selection
benefits depend on circuit configuration, shot budget, and noise condition.

\noindent This work makes the following contributions:
\begin{itemize}
    \item We formulate HQNN measurement readout as an explicit accuracy-cost design-space exploration problem over individual Pauli observables while keeping the remaining HQNN architecture fixed.

    \item We develop a DQN-guided construction framework that combines observable-level actions, QWC grouping, finite-shot validation, paired candidate training, and cached evaluation under a unified objective.

    \item We provide a controlled evaluation across two image-classification
    datasets, nine qubit-depth configurations, multiple shot budgets,
    controlled depolarizing noise, and a hardware-derived simulator noise
    model, reporting both predictive metrics and raw measurement resources.
\end{itemize}

\section{Related Work}
\subsection{Automated quantum circuit design}
Quantum architecture search (QAS) automates the design of parameterized
quantum circuits using gradient-based, reinforcement-learning, evolutionary,
and surrogate-based strategies~\cite{martyniuk2024quantum,marchisio2026hybrid}. Differentiable
methods optimize relaxed gate choices jointly with circuit parameters
\cite{zhang2022differentiable,wu2023quantumdarts}, while QuantumNAS uses a trained
SuperCircuit to co-search circuit structures and qubit mappings under device
noise~\cite{quantumnas}. Reinforcement-learning methods have also been used to
construct task-specific quantum machine learning (QML) architectures and noise-aware variational quantum circuits
\cite{dai2024quantum,patel2024curriculum}. Recent studies extend this direction
through curriculum learning and tensor-network guidance
\cite{dutta2025qas,kundu2026tensorrl}, uncertainty-calibrated graph-based
Bayesian optimization~\cite{choudhary2025graph}, and unsupervised circuit
representation learning~\cite{Sun2026quantumarchitecture}. Across these methods, the search variables describe gates, connectivity, depth, or hardware mapping,
while the measurement interface is generally fixed. Our framework shifts the
search to this interface by optimizing the output-observable subset under an
explicit measurement-cost objective. The circuit architecture remains fixed,
and the model parameters are reinitialized and trained separately for each
candidate readout.

\subsection{Learning and selecting quantum observables}
Recent studies increasingly treat measurement as a trainable or selectable
component of QML. NRQNN analyzes how Pauli and custom Hermitian observables
affect QNN trainability under noise~\cite{nrqnn}. Chen et al.\ jointly optimize
Hermitian observables and circuit parameters~\cite{chen2025learning}, with
later work extending this idea to input-dependent programmed measurements
\cite{chen2025programming}. Adaptive non-local observables expand the
measurement model~\cite{lin2025adaptive}, while their diagonal formulation
reduces parameter and classical-computation costs~\cite{tseng2026diagonal}.
Recent analysis further relates observable support and spectral structure to
QNN prediction variance~\cite{kardashin2026measurement}. Our method focuses on finite-shot
HQNN classification: it constructs a discrete subset of local Pauli operators
and ring-neighbor correlations while explicitly accounting for QWC settings
and shot executions.

\subsection{Measurement grouping and sequential search}
Compatible Pauli observables can share measurement samples, reducing distinct
circuit executions~\cite{verteletskyi2019measurement,crawford}. Recent methods
combine overlapping groups with optimized measurement allocation
\cite{li2025resource}, provide grouping guarantees for many-body observable
estimation~\cite{gresch2025guaranteed}, and develop broader variance-reduction
frameworks for Pauli sums~\cite{jorgensen2026variance}. Data-driven measurement
selection has also been studied for quantum-state learning
\cite{huang2025sequence}, but its objective is state-property prediction, not
HQNN readout design. At the system level, recent DATE work shows that scalar
circuit-quality metrics may not reliably predict executed quality
\cite{hopf2025improving}; we therefore report raw observable, group, and shot
counts alongside the normalized cost.

We use deterministic QWC grouping and equal shots per group, leaving optimal
grouping and adaptive allocation outside the present study. A DQN
\cite{dqn} navigates masked add, remove, and stop actions using a reward that
balances validation improvement and measurement cost. Our contribution is the
resulting formulation of finite-shot HQNN readout selection as a sequential,
cost-aware design problem.
\begin{figure*}[htpb]
    \centering
    \includegraphics[width=\textwidth]{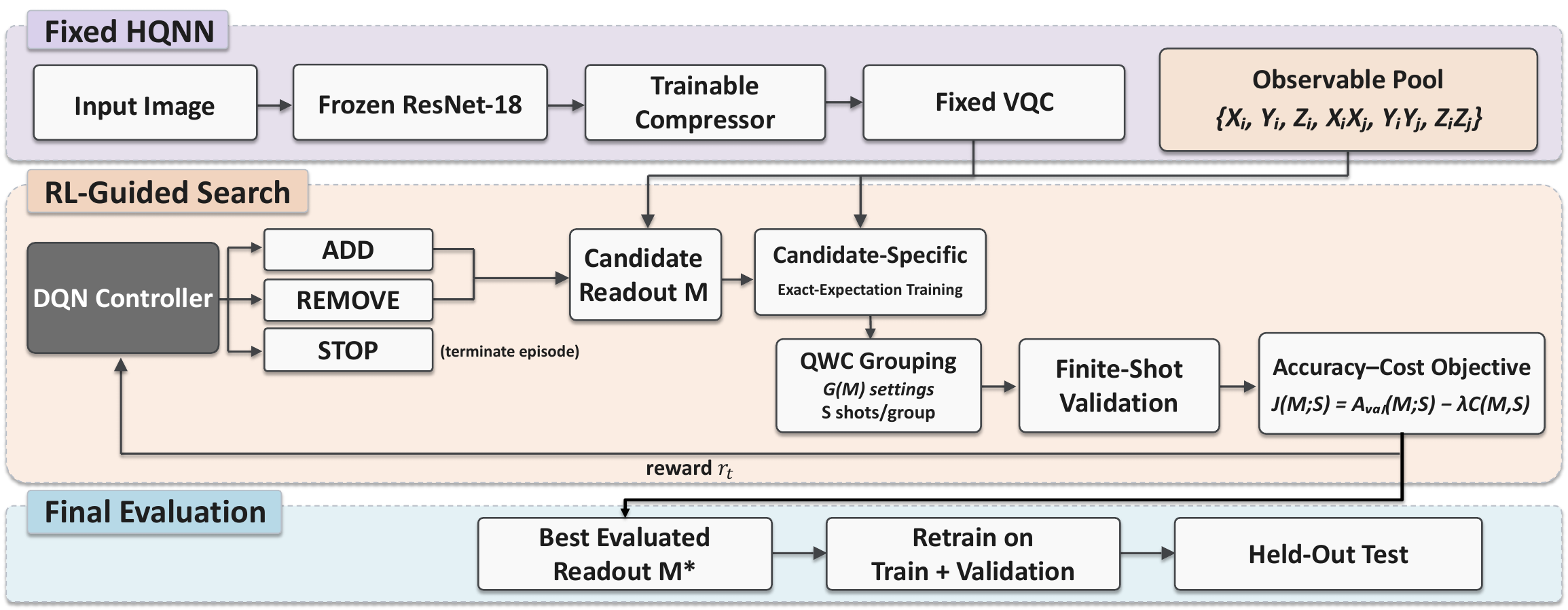}
    \caption{Cost-aware RL-guided readout selection. A DQN modifies the
    observable subset through ADD, REMOVE, and STOP actions while the HQNN
    architecture remains fixed. Candidate models are trained using exact
    expectations, evaluated using finite-shot measurements, and cached. The
    highest-scoring visited readout is selected for final training and
    held-out testing.}
    \label{fig:methodology}
\end{figure*}

\section{Proposed Methodology}
\label{sec:methodology}

We formulate HQNN readout selection as a cost-aware design-space exploration
problem. As shown in Fig.~\ref{fig:methodology}, the HQNN architecture remains
fixed during search, while a deep Q-network (DQN) sequentially modifies the
measured Pauli-observable subset. Each candidate is trained under the same
protocol and scored using finite-shot validation accuracy and measurement cost.

\subsection{HQNN and Readout Design Space}
\label{subsec:hqnn_space}

Given an image $x$, a frozen pretrained ResNet-18~\cite{resnet} produces a
cached feature vector $h(x)=f_{\mathrm{RN18}}(x)\in\mathbb{R}^{512}.$
A trainable compressor with
$W\in\mathbb{R}^{n\times512}$ and $b\in\mathbb{R}^{n}$ maps this vector to
$n$ bounded encoding angles: $    a(x)=\pi\tanh\!\left(Wh(x)+b\right)\in[-\pi,\pi]^n.$
The resulting quantum state is $    \ket{\psi(x;W,b,\theta)}
    =
    U_{\theta}E_Y(a(x))\ket{0}^{\otimes n},$
where $E_Y$ applies one $R_Y$ encoding gate per qubit and $U_{\theta}$ is a
depth-$d$ variational quantum circuit. Each variational layer applies one trainable
three-angle rotation to every qubit, followed by a fixed ring-edge CNOT
sequence. Search changes neither the circuit gates nor their connectivity.

Let $\mathcal{E}_n$ be the set of distinct undirected nearest-neighbor edges of
the $n$-qubit ring. The ordered observable universe
$\mathcal{U}_n=\{O_1,\ldots,O_{D_n}\}$ is
\begin{equation}
\begin{split}
    \mathcal{U}_n
    ={}&
    \{X_i,Y_i,Z_i\}_{i=0}^{n-1}
    \cup
    \{X_iX_j,Y_iY_j,Z_iZ_j\}_{\{i,j\}\in\mathcal{E}_n},
\end{split}
\label{eq:observable_universe}
\end{equation}
where $D_n=|\mathcal{U}_n|=6n$ for $n\geq3$.
Observables are ordered by Pauli type and qubit
or ring-edge indices. A candidate readout is a
nonempty subset
\begin{equation}
    \varnothing\neq M\subseteq\mathcal{U}_n,
    \qquad
    |M|\leq M_{\max},
    \label{eq:readout_constraint}
\end{equation}
where $M_{\max}$ is the maximum readout size, with \(n\leq M_{\max}\leq D_n\). For $O_j\in M$, the corresponding
exact quantum feature is
\begin{equation}
    z_j(x)
    =
    \bra{\psi(x;W,b,\theta)}
    O_j
    \ket{\psi(x;W,b,\theta)}.
    \label{eq:observable_expectation}
\end{equation}

\subsection{Grouped Measurement and Candidate Evaluation}
\label{subsec:candidate_evaluation}

Two Pauli strings are qubit-wise commuting (QWC) if, at every qubit, their
local Pauli factors are identical or at least one factor is the identity. QWC
observables can be measured using a common tensor-product basis. We construct a
conflict graph whose vertices are the observables in $M$ and whose edges connect
non-QWC pairs. Deterministic DSATUR coloring partitions $M$ into
\begin{equation}
    \mathcal{P}(M)
    =
    \{P_1,\ldots,P_{G(M)}\},
    \label{eq:qwc_partition}
\end{equation}
where each $P_g$ is a QWC group and $G(M)$ is the resulting number of
measurement settings. Since DSATUR is a graph-coloring heuristic, $G(M)$ is not
assumed to be globally minimal.
Each group is executed using $S$ shots. For $O_j\in P_g$, let
$v_{j,s}^{(g)}\in\{-1,+1\}$ denote its parity outcome in shot $s$. Its
finite-shot estimator is
\begin{equation}
    \widehat{z}_j(x;S)
    =
    \frac{1}{S}
    \sum_{s=1}^{S}v_{j,s}^{(g)}.
    \label{eq:finite_shot_estimator}
\end{equation}
Observables in the same group share measurement samples, so their estimation
errors may be correlated.

To keep the classifier input dimension fixed across candidate readouts, the
features are embedded into
$\widetilde{\mathbf{z}}(x;M,S)\in\mathbb{R}^{D_n}$:
\begin{equation}
    \widetilde{z}_j(x;M,S)
    =
    \begin{cases}
        \widehat{z}_j(x;S), & O_j\in M,\\
        0,                  & O_j\notin M.
    \end{cases}
    \label{eq:masked_readout}
\end{equation}
During exact-expectation training, $\widehat{z}_j(x;S)$ is replaced by
$z_j(x)$. A fixed-width classical head
$g_{\omega}:\mathbb{R}^{D_n}\rightarrow\mathbb{R}^{K}$ maps the masked feature
vector to logits for $K$ classes:
\begin{equation}
    \ell(x;M,S)
    =
    g_{\omega}\!\left(
    \widetilde{\mathbf{z}}(x;M,S)
    \right).
    \label{eq:prediction_head}
\end{equation}
Therefore, all readouts at a fixed qubit count use the same classifier input
width and parameter count.

Let $\Theta=\{W,b,\theta,\omega\}$ denote all trainable HQNN parameters. For
each candidate and training seed, $\Theta$ is freshly initialized and optimized
using exact expectation values and cross-entropy loss. Let $\mathcal{R}$ denote
the common set of candidate-training seeds. Using the same seed set for every
candidate provides paired initialization conditions.

After training, the learned parameters are copied to a finite-shot model and
evaluated on the validation set without further optimization. The candidate
accuracy is
\begin{equation}
    A_{\mathrm{val}}(M;S)
    =
    \frac{1}{|\mathcal{R}|}
    \sum_{r\in\mathcal{R}}
    \operatorname{ValAcc}^{(r)}(M;S),
    \label{eq:validation_accuracy}
\end{equation}
where \(\operatorname{ValAcc}^{(r)}(M;S)\) denotes the finite-shot validation accuracy of the candidate trained using seed \(r\). 
Readout--seed evaluations are cached, so revisiting a candidate does not
initiate another HQNN fit. This simulator-assisted protocol uses exact
expectations during optimization and does not assume that exact gradients are
available on physical hardware.

\subsection{Cost-Aware Objective}
\label{subsec:cost_objective}

We distinguish the observable count $|M|$, measurement-setting count $G(M)$,
and shot executions per input: $    N_{\mathrm{shot}}(M,S)=G(M)S.$
The normalized measurement-cost surrogate is
\begin{equation}
\begin{split}
    C(M,S)
    ={}&
    w_o\frac{|M|}{D_n}
    +
    w_g\frac{G(M)}{G_{\mathrm{ref}}}
    +
    w_s\frac{G(M)S}
    {G_{\mathrm{ref}}S_{\mathrm{ref}}},
\end{split}
\label{eq:measurement_cost}
\end{equation}
where $G_{\mathrm{ref}}=G(\mathcal{U}_n)$,
$S_{\mathrm{ref}}$ is the reference shot budget, $    w_o,w_g,w_s\geq0,$ and $w_o+w_g+w_s=1.$
The three terms represent readout size, basis settings, and shot executions.
At a fixed $S$, the group and shot terms are proportional and are not treated
as independent measured resources. We therefore report the raw values of
$|M|$, $G(M)$, and $N_{\mathrm{shot}}(M,S)$ with the normalized cost.

The validation objective is $    J(M;S)
    =
    A_{\mathrm{val}}(M;S)
    -
    \lambda C(M,S),$
where $\lambda\geq0$ controls the accuracy--cost trade-off and validation
accuracy is represented on the $[0,1]$ scale.

\subsection{RL-Guided Readout Search}
\label{subsec:rl_search}

Direct enumeration requires evaluating a combinatorial number of observable
subsets. We formulate readout construction as a finite-horizon sequential
decision problem and use a DQN~\cite{dqn} to select subset modifications.

Each episode starts from the standard single-qubit Pauli-$Z$ readout $M_0=\{Z_0,\ldots,Z_{n-1}\}.$
At step $t$, the controller state is
\begin{equation}
\begin{split}
    s_t
    =
    \Bigg[
    \mathbf{m}_t,\,
    \frac{|M_t|}{D_n},\,
    \frac{G(M_t)}{G_{\mathrm{ref}}},\,
    \frac{G(M_t)S}{G_{\mathrm{ref}}S_{\mathrm{ref}}},\,
    \frac{t}{T}
    \Bigg],
\end{split}
\label{eq:dqn_state}
\end{equation}
where $\mathbf{m}_t\in\{0,1\}^{D_n}$ is the binary
mask representing $M_t$, $t$ is the current episode
step, and $T$ is the episode-step limit, yielding
a controller state $\mathbf{s}_t\in\mathbb{R}^{D_n+4}$.

The action space is
\begin{equation}
    \mathcal{A}
    =
    \left\{
    \operatorname{ADD}(O_j),
    \operatorname{REMOVE}(O_j)
    \right\}_{j=1}^{D_n}
    \cup
    \{\operatorname{STOP}\},
    \label{eq:action_space}
\end{equation}
with $|\mathcal{A}|=2D_n+1$. The valid-action set
$\mathcal{A}_{\mathrm{valid}}(s_t)$ masks additions of selected observables,
removals of absent observables, removals that would empty the readout, and
additions that would violate $M_{\max}$.

An $\epsilon$-greedy policy selects a random valid action with probability
$\epsilon$ and otherwise chooses
\begin{equation}
    a_t
    =
    \arg\max_{a\in\mathcal{A}_{\mathrm{valid}}(s_t)}
    Q_{\phi}(s_t,a),
    \label{eq:dqn_policy}
\end{equation}
where $Q_{\phi}$ is the online action-value network with parameters $\phi$.
The exploration probability is decayed after each episode.

For an ADD or REMOVE transition, the reward is
\begin{equation}
    r_t
    =
    J(M_{t+1};S)
    -
    J(M_t;S)
    -
    \eta,
    \label{eq:dqn_reward}
\end{equation}
where $\eta\geq0$ penalizes unnecessary subset
modifications. STOP produces $M_{t+1}=M_t$,
$r_t=0$, and a terminal transition. Reaching
the episode limit also terminates the episode.
For $\gamma=1$, the cumulative reward over $L$
modifications equals
$J(M_L;S)-J(M_0;S)-L\eta$.
Final selection retains the highest-scoring
evaluated readout independently of the terminal
state.

The replay buffer stores
$(s_t,a_t,r_t,s_{t+1},d_t)$ and the valid-action
mask for the next state, where
$d_t\in\{0,1\}$ is the terminal indicator.
Let $Q_{\bar{\phi}}$ denote the target network
with parameters $\bar{\phi}$. The
temporal-difference target is
\begin{equation}
    y_t
    =
    r_t
    +
    \gamma(1-d_t)
    \max_{a\in\mathcal{A}_{\mathrm{valid}}(s_{t+1})}
    Q_{\bar{\phi}}(s_{t+1},a),
    \label{eq:td_target}
\end{equation}
where $\gamma\in[0,1]$ is the discount factor,
and the bootstrap term is defined as zero for
terminal transitions. The online network is
optimized by averaging the following
per-transition Huber loss over the sampled
replay minibatch:
\begin{equation}
    \mathcal{L}_{\mathrm{DQN}}(\phi)
    =
    \operatorname{Huber}
    \left(
    Q_{\phi}(s_t,a_t)-y_t
    \right).
    \label{eq:dqn_loss}
\end{equation}
Replay optimization begins once a full minibatch
is available, with gradient clipping applied to
limit large parameter updates.

The target network is initialized from the online network and scheduled for
copying every 25 replay updates. Under the reported interaction and replay
budgets, this condition is not reached, so the target network remains fixed
during each search run. The global interaction budget $B$ counts ADD, REMOVE,
and STOP actions. Since STOP actions and cached candidates consume interactions
without initiating new HQNN fits, controller interactions and candidate fits
are reported separately. An episode may terminate before the global budget is
exhausted; subsequent episodes restart from $M_0$ while retaining the online
network and replay buffer.

\begin{algorithm}[t]
\caption{RL-Guided Cost-Aware Readout Search}
\label{alg:readout_search}
\footnotesize
\begin{algorithmic}[1]
\Require $\mathcal{U}_n$, $M_0$, $M_{\max}$, budgets $B$, $T$, and $E_{\max}$,
shot budget $S$
\Ensure Selected readout $M^*$
\State Initialize $Q_{\phi}$, $Q_{\bar{\phi}}\gets Q_{\phi}$, replay, and cache
\State Evaluate and cache $M_0$; set $M^*\gets M_0$ and $b\gets0$
\For{$e=1,\ldots,E_{\max}$ while $b<B$}
    \State Set $M\gets M_0$
    \For{$t=0,\ldots,T-1$ while $b<B$}
        \State Construct $s_t$ and $\mathcal{A}_{\mathrm{valid}}(s_t)$
        \State Select $a_t$ using the masked $\epsilon$-greedy policy
        \If{$a_t=\operatorname{STOP}$}
            \State Set $M'\gets M$, $r_t\gets0$, and $d_t\gets1$
        \Else
            \State Apply $a_t$ to obtain $M'$ and evaluate it if uncached
            \State Set $r_t\gets J(M';S)-J(M;S)-\eta$
            \State Set $d_t\gets1$ if $t=T-1$; otherwise set $d_t\gets0$
        \EndIf
        \State Store the transition and next valid-action mask
        \State Update $Q_{\phi}$ from replay when a minibatch is available
        \State Update $M^*$ if $J(M';S)>J(M^*;S)$
        \State Set $M\gets M'$ and $b\gets b+1$
        \If{$d_t=1$} \State \textbf{break} \EndIf
    \EndFor
    \State Decay $\epsilon$
\EndFor
\State \Return $M^*$
\end{algorithmic}
\end{algorithm}

\subsection{Final Selection and Testing}
\label{subsec:final_testing}

Let $\mathcal{V}$ denote the set of readouts evaluated during search. The
returned design is $M^* =\arg\max_{M\in\mathcal{V}}J(M;S).$
Thus, $M^*$ is the best observed validation design; global optimality over the
full combinatorial space is not assumed.

For each final-training seed, an HQNN using $M^*$ is freshly initialized and
trained on the combined training and validation partitions using exact
expectation values. Its parameters are then evaluated on the held-out test set
under the specified deployment shot budgets. The test set is excluded from
controller learning, candidate selection, and hyperparameter selection.

\vspace{-0.25cm}
\section{Results}
\subsection{Experimental Setup}
\label{subsec:experimental_setup}

\paragraph{Datasets and Architecture}
We evaluate Fashion-MNIST (10 classes) and Hymenoptera
Ants\&Bees (two classes). For Fashion-MNIST, we use
2000 training, 500 validation, and 500 test samples.
For Ants\&Bees, the training partition is split into
stratified training and validation subsets using an 80:20
ratio, while the validation partition is reserved
for held-out testing. The main comparisons use
$n=8$ qubits and circuit depth $d=3$. The configuration study
varies $n\in\{4,6,8\}$ and $d\in\{1,2,3\}$, yielding nine
configurations per dataset.

\paragraph{Training, selection, and reporting}
HQNN training uses exact expectation values and Adam
with a learning rate of $10^{-3}$, a batch size of 32,
and three candidate-training and ten final-training epochs.
Candidate readouts are ranked using finite-shot validation
at $S=100$ shots per QWC measurement group.
The cost-penalty coefficient is $\lambda=0.1$, and accuracy
enters the selection objective on the $[0,1]$ scale.
The cost weights are $(w_o,w_g,w_s)=(0.2,0.3,0.5)$,
with $G_{\mathrm{ref}}=3$, $S_{\mathrm{ref}}=1024$ and $M_{\max}=24$.
The DQN uses two hidden layers of 128 units with ReLU
activation, Adam with a learning rate of $10^{-3}$, $\gamma=0.95$,
$\eta=0.002$, a replay-buffer capacity of 5000,
and a minibatch size of 16.
The episode limits are $T=12$ and $E_{\max}=20$,
with $\epsilon$ decaying from 0.9 by a factor of 0.92
per episode to a minimum of 0.05.
After selection, the chosen readout is retrained from scratch
on the combined training and validation partitions.
Candidate training and final evaluation use seeds
$\{1,48,550\}$, with predictive metrics reported as
mean $\pm$ standard deviation across final training runs.
These deviations do not capture variability across independent
repetitions of the readout search. The main search comparison
uses search seed 48.
The held-out test set is excluded from readout selection.

\paragraph{Comparisons and search effort}
The fixed-readout study evaluates $X$, $Y$, $Z$, $XYZ$, $XX$,
$YY$, $ZZ$, and $Z+ZZ$. The main search comparison includes
Fixed-$Z$ as a reference, random search, greedy search,
and constructive UCB.
The DQN uses a global budget of $B=30$ controller interactions.
Since interactions may revisit cached readouts or terminate
an episode, the number of HQNN fits is reported separately
from controller interactions. The main comparisons require
3, 90, 690, 93, and 84 candidate fits for Fixed-$Z$,
random, greedy, UCB, and DQN, respectively.
Greedy serves as a higher-budget reference with no
matched constraint on candidate fits.
Deployment resources are reported as observable count,
QWC-group count, shot executions per input, and
normalized measurement cost.
\paragraph{Shot-budget and noise studies}
The deployment-budget study holds the selected readouts and
trained parameters fixed and evaluates exact expectations and
$S\in\{32,100,256,1024\}$ shots per group; it does not perform
budget-specific reselection. The noise study uses
$n=8$, $d=3$, and 100 shots per group for both validation
and testing. It evaluates native depolarizing noise at
$p\in\{0.001,0.002,0.005\}$ and a Qiskit simulation based on
FakeSherbrooke. Training remains based on ideal exact
expectations. We distinguish readouts selected using noisy
validation from ideal-selected DQN readouts transferred to
noisy evaluation. 

\vspace{-0.3cm}
\subsection{RQ1: How Strongly Does Readout Choice Affect HQNN Performance?}

RQ1 isolates the effect of readout choice by fixing the feature extractor,
eight-qubit depth-three circuit, classifier, training protocol, and shot budget
per measurement group. As shown in Table~\ref{tab:e1_combined}, changing only
the measured observables substantially affects predictive performance,
measurement demand, and run-to-run variability.
On Fashion-MNIST, accuracy ranges by 49.53 percentage points, from 26.07\%
with $Y$ to 75.60\% with $Z+ZZ$. The latter improves upon $Z$ by 2.67
points and 0.0231 macro F1 without increasing the measurement-group or shot
count. In contrast, $XYZ$ is slightly less accurate than $Z$ despite using
three times as many shot executions. On Ants\&Bees, accuracy ranges by 28.54
points. $XYZ$ exceeds $Z$ by 4.14 points but requires three measurement
settings, while $Z+ZZ$ is the strongest single-setting configuration at
89.11\%. The large deviations observed for $YY$ and $X$ indicate
run-to-run sensitivity; with three final-training seeds, these patterns are
descriptive and do not establish statistical significance.

\begin{table*}[htpb]
\centering
\caption{Fixed-readout comparison on Fashion-MNIST and
Ants\&Bees ($n=8$, $d=3$, $S=100$ shots per group)
under identical architecture and training settings.
Results are mean $\pm$ standard deviation across three
final-training seeds. F1, precision, and recall are
macro-averaged; ROC-AUC is binary for Ants\&Bees and
macro one-vs-rest for Fashion-MNIST. Bold indicates the
best predictive results, and underlining marks the best
single-setting accuracy when it differs from the highest accuracy.}
\label{tab:e1_combined}
\setlength{\tabcolsep}{3pt}
\renewcommand{\arraystretch}{1.05}
\begin{tabular}{l l c c c c c c c c}
\toprule
Dataset & Readout
& Accuracy (\%)
& Macro F1
& Precision
& Recall
& AUC
& $|M|$
& $G$
& Shots/input
\\
\midrule

\multirow{8}{*}{\rotatebox[origin=c]{90}{Fashion-MNIST}}
& $X$
& $38.20 \pm 7.93$
& $0.3521 \pm 0.0692$
& $0.3558 \pm 0.0624$
& $0.3807 \pm 0.0810$
& $0.7816 \pm 0.0295$
& 8 & 1 & 100
\\
& $Y$
& $26.07 \pm 5.06$
& $0.2418 \pm 0.0458$
& $0.2486 \pm 0.0489$
& $0.2552 \pm 0.0477$
& $0.6910 \pm 0.0432$
& 8 & 1 & 100
\\
& $Z$
& $72.93 \pm 1.33$
& $0.7171 \pm 0.0116$
& $0.7212 \pm 0.0138$
& $0.7310 \pm 0.0128$
& $0.9540 \pm 0.0066$
& 8 & 1 & 100
\\
& $XYZ$
& $72.53 \pm 3.97$
& $0.7141 \pm 0.0462$
& $0.7188 \pm 0.0504$
& $0.7287 \pm 0.0427$
& $0.9540 \pm 0.0105$
& 24 & 3 & 300
\\
& $XX$
& $66.07 \pm 4.01$
& $0.6484 \pm 0.0403$
& $0.6673 \pm 0.0472$
& $0.6565 \pm 0.0347$
& $0.9316 \pm 0.0110$
& 8 & 1 & 100
\\
& $YY$
& $53.33 \pm 16.71$
& $0.5048 \pm 0.1784$
& $0.5156 \pm 0.1684$
& $0.5244 \pm 0.1751$
& $0.8794 \pm 0.0593$
& 8 & 1 & 100
\\
& $ZZ$
& $69.87 \pm 5.39$
& $0.6695 \pm 0.0753$
& $0.7159 \pm 0.0211$
& $0.6973 \pm 0.0590$
& $0.9532 \pm 0.0103$
& 8 & 1 & 100
\\
& $Z+ZZ$
& $\mathbf{75.60 \pm 1.40}$
& $\mathbf{0.7402 \pm 0.0131}$
& $\mathbf{0.7525 \pm 0.0208}$
& $\mathbf{0.7514 \pm 0.0123}$
& $\mathbf{0.9593 \pm 0.0040}$
& 16 & 1 & 100
\\

\midrule

\multirow{8}{*}{\rotatebox[origin=c]{90}{Ants\&Bees}}
& $X$
& $68.41 \pm 20.25$
& $0.6499 \pm 0.2578$
& $0.6996 \pm 0.1795$
& $0.6976 \pm 0.1820$
& $0.8366 \pm 0.0583$
& 8 & 1 & 100
\\
& $Y$
& $62.96 \pm 2.95$
& $0.6255 \pm 0.0248$
& $0.6376 \pm 0.0294$
& $0.6318 \pm 0.0242$
& $0.7049 \pm 0.0452$
& 8 & 1 & 100
\\
& $Z$
& $87.36 \pm 6.18$
& $0.8726 \pm 0.0612$
& $0.8800 \pm 0.0577$
& $0.8738 \pm 0.0563$
& $0.9429 \pm 0.0389$
& 8 & 1 & 100
\\
& $XYZ$
& $\mathbf{91.50 \pm 1.31}$
& $\mathbf{0.9138 \pm 0.0140}$
& $\mathbf{0.9194 \pm 0.0087}$
& $\mathbf{0.9124 \pm 0.0172}$
& $\mathbf{0.9640 \pm 0.0058}$
& 24 & 3 & 300
\\
& $XX$
& $88.89 \pm 2.61$
& $0.8875 \pm 0.0275$
& $0.8927 \pm 0.0212$
& $0.8875 \pm 0.0295$
& $0.9569 \pm 0.0112$
& 8 & 1 & 100
\\
& $YY$
& $67.54 \pm 18.65$
& $0.6721 \pm 0.1892$
& $0.6742 \pm 0.1912$
& $0.6728 \pm 0.1889$
& $0.7279 \pm 0.1998$
& 8 & 1 & 100
\\
& $ZZ$
& $88.24 \pm 3.00$
& $0.8820 \pm 0.0304$
& $0.8835 \pm 0.0321$
& $0.8852 \pm 0.0329$
& $0.9487 \pm 0.0122$
& 8 & 1 & 100
\\
& $Z+ZZ$
& $\underline{89.11 \pm 2.30}$
& $0.8906 \pm 0.0230$
& $0.8910 \pm 0.0230$
& $0.8925 \pm 0.0228$
& $0.9506 \pm 0.0110$
& 16 & 1 & 100
\\

\bottomrule
\end{tabular}
\end{table*}

\noindent\textbf{RQ1 Finding.}
Readout choice materially affects predictive performance and measurement
demand, and no fixed readout dominates both datasets.

\vspace{-0.25cm}
\subsection{RQ2: Can Readout Search Reduce Measurement Cost While Preserving Predictive Performance?}

RQ2 compares DQN-guided selection with Fixed-$Z$, random,
greedy, and UCB strategies under the same final-training
protocol. As shown in Table~\ref{tab:e2_combined}, the DQN
selects 13-observable readouts requiring two QWC groups
and 200 shot executions per input. Relative to random search,
it reduces shot executions by 33.3\% and normalized cost
by 31.0\%, with accuracy reductions of 2.27 points on
Fashion-MNIST and 3.70 points on Ants\&Bees. Relative to
UCB, it reduces cost by 33.7--34.9\%, while accuracy changes
by $+0.67$ and $-0.87$ points. Compared with Fixed-$Z$,
the DQN improves accuracy by 0.67 and 2.40 points at the
cost of one additional measurement group. It also requires
84 candidate fits, compared with 690 for the high-budget
greedy reference, while improving accuracy by 3.80 and
6.97 points. On Fashion-MNIST, the fixed $Z+ZZ$ readout
achieves higher mean accuracy than DQN (75.60\% versus
73.60\%) with half the shot executions.

\begin{table*}[htbp]
\centering
\caption{Comparison of readout-selection methods on Fashion-MNIST and
Ants\&Bees at $S=100$ shots per QWC measurement group. Predictive metrics
are mean $\pm$ standard deviation across three final-training seeds.
$N_{\mathrm{shot}}$ is the number of shot executions per input, and $C$ is
the normalized measurement-cost surrogate. Fits and Hours report the HQNN
training runs and wall-clock time consumed by each selection procedure.
Wall-clock measurements are specific to the evaluated computing environment.
Bold metric values indicate the highest mean predictive result for each
dataset.}
\label{tab:e2_combined}
\setlength{\tabcolsep}{2.5pt}
\renewcommand{\arraystretch}{1.05}

\begin{tabular}{@{}llccccc cccc cc@{}}
\toprule
& &
\multicolumn{5}{c}{Predictive Performance} &
\multicolumn{4}{c}{Deployment Resources} &
\multicolumn{2}{c}{Search Effort}
\\
\cmidrule(lr){3-7}
\cmidrule(lr){8-11}
\cmidrule(lr){12-13}
Dataset & Method
& Accuracy (\%)
& Macro F1
& Prec.
& Recall
& AUC
& $|M|$
& $G$
& $N_{\mathrm{shot}}$
& $C$
& Fits
& Hours
\\
\midrule

\multirow{5}{*}{\rotatebox[origin=c]{90}{Fashion-MNIST}}
& Fixed-$Z$
& $72.93 \pm 1.33$
& $0.7171 \pm 0.0116$
& $0.7212 \pm 0.0138$
& $0.7310 \pm 0.0128$
& $0.9540 \pm 0.0066$
& 8 & 1 & 100 & 0.1496 & 3 & 0.02
\\

& Random
& $\mathbf{75.87 \pm 0.42}$
& $\mathbf{0.7514 \pm 0.0053}$
& $\mathbf{0.7715 \pm 0.0225}$
& $\mathbf{0.7597 \pm 0.0018}$
& $\mathbf{0.9614 \pm 0.0054}$
& 16 & 3 & 300 & 0.4155 & 90 & 1.98
\\

& Greedy
& $69.80 \pm 6.06$
& $0.6826 \pm 0.0663$
& $0.7104 \pm 0.0442$
& $0.6981 \pm 0.0690$
& $0.9506 \pm 0.0047$
& 5 & 1 & 100 & 0.1371 & 690 & 6.32
\\

& UCB
& $72.93 \pm 3.35$
& $0.7277 \pm 0.0369$
& $0.7434 \pm 0.0366$
& $0.7260 \pm 0.0369$
& $0.9589 \pm 0.0066$
& 20 & 3 & 300 & 0.4322 & 93 & 1.51
\\

& \textbf{DQN (ours)}
& $73.60 \pm 2.60$
& $0.7252 \pm 0.0259$
& $0.7293 \pm 0.0233$
& $0.7353 \pm 0.0237$
& $0.9564 \pm 0.0097$
& 13 & 2 & 200 & 0.2867 & 84 & 1.19
\\

\addlinespace[3pt]
\cmidrule(lr){2-13}
\addlinespace[2pt]

\multirow{5}{*}{\rotatebox[origin=c]{90}{Ants\&Bees}}
& Fixed-$Z$
& $87.36 \pm 6.18$
& $0.8726 \pm 0.0612$
& $0.8800 \pm 0.0577$
& $0.8738 \pm 0.0563$
& $0.9429 \pm 0.0389$
& 8 & 1 & 100 & 0.1496 & 3 & 0.00
\\

& Random
& $\mathbf{93.46 \pm 1.13}$
& $\mathbf{0.9343 \pm 0.0112}$
& $\mathbf{0.9341 \pm 0.0117}$
& $\mathbf{0.9349 \pm 0.0101}$
& $\mathbf{0.9653 \pm 0.0083}$
& 16 & 3 & 300 & 0.4155 & 90 & 0.18
\\

& Greedy
& $82.79 \pm 4.82$
& $0.8272 \pm 0.0488$
& $0.8275 \pm 0.0494$
& $0.8291 \pm 0.0506$
& $0.9041 \pm 0.0428$
& 5 & 2 & 200 & 0.2534 & 690 & 1.15
\\

& UCB
& $90.63 \pm 0.38$
& $0.9058 \pm 0.0035$
& $0.9058 \pm 0.0040$
& $0.9066 \pm 0.0025$
& $0.9458 \pm 0.0143$
& 22 & 3 & 300 & 0.4405 & 93 & 0.15
\\

& \textbf{DQN (ours)}
& $89.76 \pm 1.89$
& $0.8967 \pm 0.0181$
& $0.9029 \pm 0.0188$
& $0.8974 \pm 0.0135$
& $0.9545 \pm 0.0261$
& 13 & 2 & 200 & 0.2867 & 84 & 0.13
\\

\bottomrule
\end{tabular}
\end{table*}

\noindent\textbf{RQ2 Finding.}
DQN-guided search identifies a lower-cost operating point with fewer candidate fits, but does not dominate every baseline in predictive accuracy.

\subsection{RQ3: How Does Deployment Shot Budget Affect Selected-Readout Performance?}

\begin{figure}[!htbp]
\centering
\includegraphics[width=\linewidth]{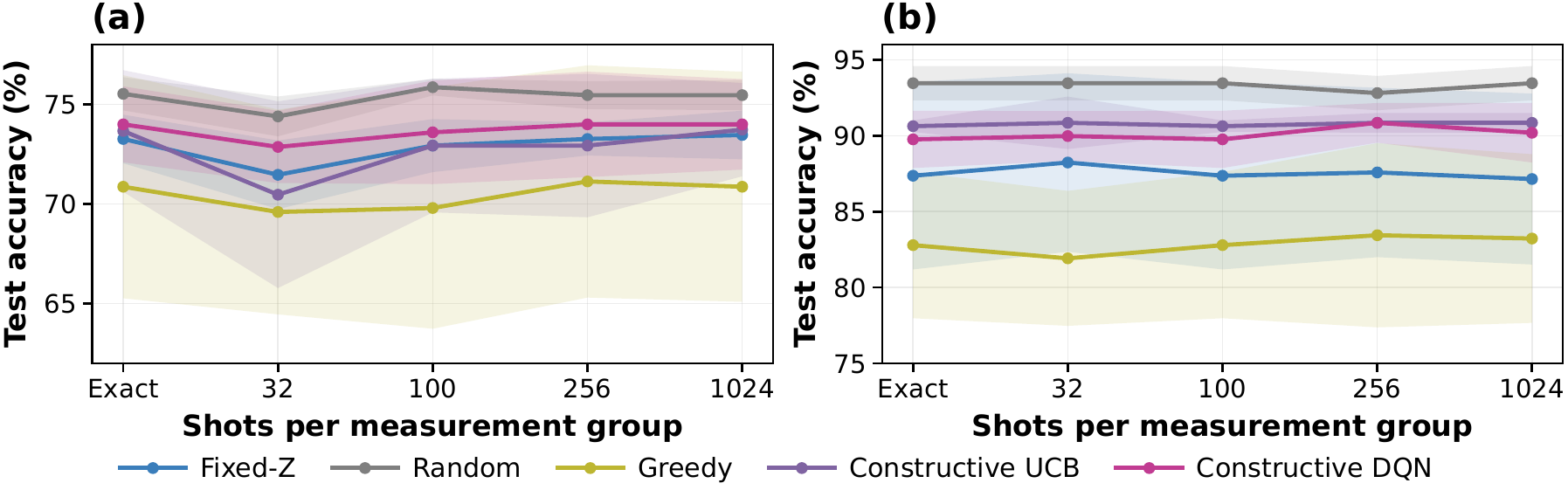}
\caption{Shot-budget robustness on (a) Fashion-MNIST and (b) Ants\&Bees. Readouts selected using $S=100$ validation shots are held fixed during exact-expectation and finite-shot testing. Lines show mean test accuracy and shaded regions indicate $\pm1$ standard deviation across three final-training seeds. Since $S$ denotes shots per QWC measurement group, the total shots per input are $N_{\mathrm{shot}}=G(M)S$.}
\label{fig:shots}
\end{figure}

RQ3 evaluates fixed readouts and trained parameters
under exact inference and $S\in\{32,100,256,1024\}$
shots per QWC group, isolating inference-time shot sensitivity.
On Fashion-MNIST (Fig.~\ref{fig:shots}(a)), all methods attain
their lowest mean accuracy at $S=32$. DQN decreases from
74.00\% under exact inference to 72.87\%, then returns to
74.00\% at $S=256$ and $1024$. Random search retains the
highest mean throughout, while UCB has the largest
exact-to-32-shot decrease at 3.20 points. At $S=1024$,
every method is within 0.20 points of its exact mean.
Equal values of $S$ also imply different total budgets:
at $S=32$, Fixed-$Z$ and greedy use 32 shots per input,
DQN uses 64, and random and UCB use 96.

\noindent\textbf{RQ3 Finding.}
The selected readouts approach exact-inference performance as the shot budget
increases; the experiment does not test budget-specific readout reselection.

\subsection{RQ4: How Does HQNN Configuration Affect Readout-Selection Performance?}

\begin{figure}[htpb]
\centering
\includegraphics[width=0.9\columnwidth]{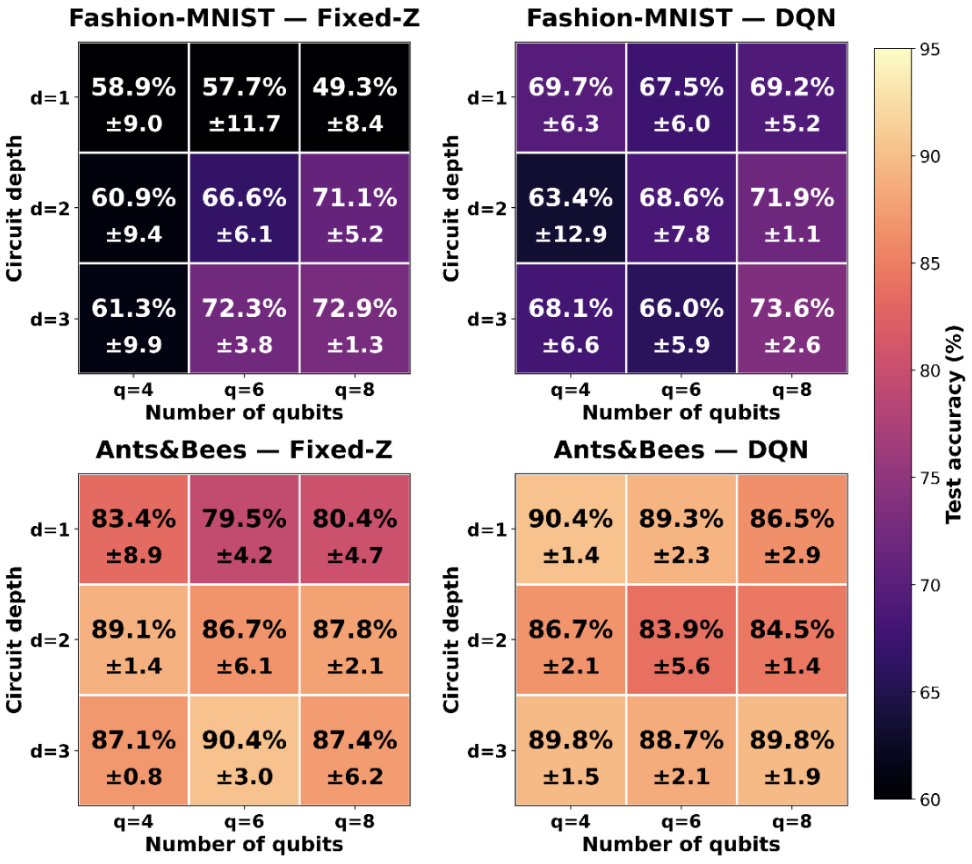}
\caption{Mean test accuracy across qubit-depth configurations for
Fixed-$Z$ and DQN-selected readouts on Fashion-MNIST and Ants\&Bees.
Each cell reports mean $\pm$ standard deviation across three final-training
seeds. Rows indicate circuit depth, and columns indicate qubit count.}
\label{fig:e5}
\end{figure}

RQ4 compares Fixed-$Z$ and DQN-selected readouts for
$n\in\{4,6,8\}$ and $d\in\{1,2,3\}$ at $S=100$. As shown in
Fig.~\ref{fig:e5}, the benefit of readout optimization
depends on both the dataset and HQNN configuration.

On Fashion-MNIST, DQN exceeds Fixed-$Z$ in eight of nine configurations. Its
largest gain is 19.93 points at $(n,d)=(8,1)$, followed by 10.80 points at
$(4,1)$ and 9.80 points at $(6,1)$. The exception is $(6,3)$, where
Fixed-$Z$ leads by 6.27 points. On Ants\&Bees, DQN leads in five of nine
configurations, with a maximum gain of 9.80 points at $(6,1)$; Fixed-$Z$
leads at $(4,2)$, $(6,2)$, $(6,3)$, and $(8,2)$. Accuracy does not improve
monotonically with depth for most DQN configurations, and several cells show
substantial seed variation.
\noindent\textbf{RQ4 Finding.}
Readout-selection gains are configuration dependent, with the largest
improvements occurring in several shallow circuits.

\subsection{RQ5: How Does Noise Affect the Accuracy-Cost Trade-off of Selected Readouts?}
\begin{figure}[htpb]
\centering
\includegraphics[width=0.8\linewidth]{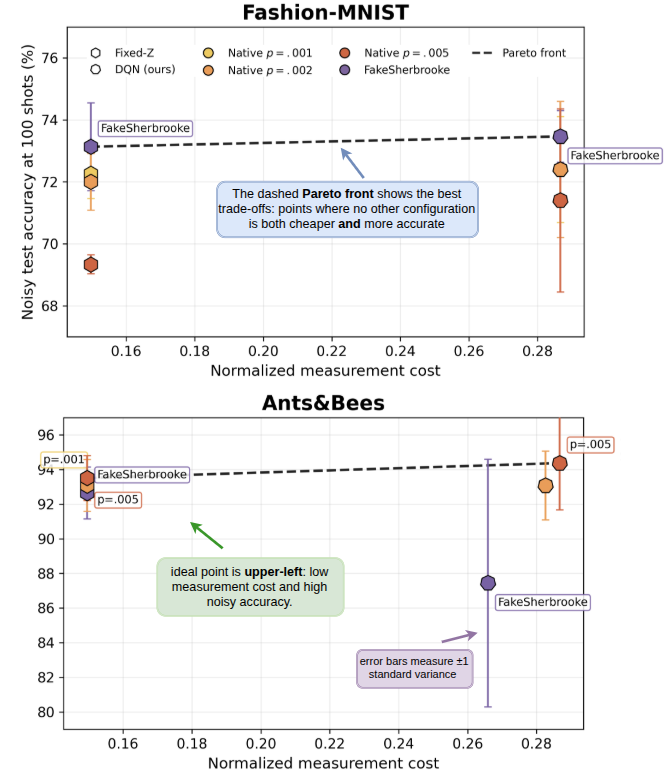}
\caption{Accuracy-measurement-cost trade-off for the $n=8$, $d=3$ HQNN
under controlled depolarizing noise
$p\in\{0.001,0.002,0.005\}$ and the FakeSherbrooke simulator noise model.
The top and bottom panels show Fashion-MNIST and Ants\&Bees, respectively.
All results use 100 shots per QWC measurement group and report the mean
across three final-training seeds. Lower normalized cost and higher test
accuracy are preferred. Dashed lines identify nondominated plotted points
within each dataset and are descriptive because the points include different
noise conditions.}
\label{fig:e6_pareto}
\vspace{-0.5cm}
\end{figure}

RQ5 evaluates the $n=8$, $d=3$ HQNN at $S=100$ under single-qubit
depolarizing noise $p\in\{0.001,0.002,0.005\}$ and the FakeSherbrooke
simulator noise model. Candidate training uses exact expectations, while
selection and testing use noisy finite-shot evaluation. The resulting
accuracy-cost trade-offs are shown in Fig.~\ref{fig:e6_pareto}.

On Fashion-MNIST, DQN improves upon Fixed-$Z$ by 0.13, 0.40, and 2.07
points as $p$ increases from 0.001 to 0.005, while normalized cost increases
from 0.1496 to 0.2867. Under FakeSherbrooke, the difference is 0.33 points
in favor of DQN. On Ants\&Bees, the controlled-noise differences range from
$-0.44$ to $+0.86$ points. FakeSherbrooke produces a larger separation:
Fixed-$Z$ obtains $92.64\pm1.50\%$, noisy-validation DQN obtains
$87.45\pm7.15\%$, and the ideal-selected DQN readout transferred to the same
noise model obtains $95.67\pm1.98\%$. Thus, noisy validation under a short
search budget does not guarantee the strongest held-out configuration.

\noindent\textbf{RQ5 Finding.}
Noise changes the accuracy-cost ordering, and the preferred readout depends
on the dataset, noise model, and selection condition.

\vspace{-0.5cm}
\section{Discussion and Limitations}

The results show that HQNN readout quality depends on both the selected
observables and their QWC grouping structure. A larger observable set does
not guarantee higher accuracy and can increase measurement demand. No
readout dominates across datasets, circuit configurations, and noise
conditions. The DQN should therefore be interpreted as an accuracy-cost
search mechanism: it identifies lower-cost operating points, although it
does not achieve the highest accuracy in every comparison. Unlike continuous measurement-basis optimization,
our approach selects discrete Pauli-observable subsets
under an explicit measurement-cost objective.
The offline search cost is incurred during selection,
and the selected readout can be reused during inference.

\noindent\textbf{Limitations.}
Candidate training uses exact simulator expectations, and the noise
experiments do not constitute physical-hardware execution. The study covers
two datasets, a restricted Pauli-observable pool, one controller seed, and a
30-interaction search budget; it does not establish DQN convergence or global
optimality. Readouts are selected at $S=100$, and the cost surrogate excludes
device latency and compilation overhead.

\vspace{-0.3cm}
\section{Conclusion}

This work introduced a cost-aware RL-guided framework for optimizing HQNN
measurement readouts. Changing only the readout produces accuracy ranges of
49.53 percentage points on Fashion-MNIST and 28.54 points on Ants\&Bees.
The best fixed readout is dataset dependent: $Z+ZZ$ leads on Fashion-MNIST
using one measurement setting, whereas $XYZ$ leads on Ants\&Bees using three
settings. Relative to random search, the DQN reduces shot executions by
33.3\% and normalized measurement cost by 31.0\%, with accuracy reductions of 2.27 and 3.70 percentage points
on Fashion-MNIST and Ants\&Bees, respectively. These results establish measurement
readout selection as an explicit HQNN accuracy--cost optimization problem.
Future work will study independent controller runs, broader observable pools,
budget-specific reselection, and execution on quantum hardware.

\section*{Acknowledgment}
 This work was supported in part by the NYUAD Center for Quantum and Topological Systems (CQTS), funded by Tamkeen under the NYUAD Research Institute grant CG008. This research was carried out on the High Performance Computing resources at New York University Abu Dhabi.

\section*{Generative AI Use Disclosure}

During the preparation of this work, the authors used Generative AI tools (specifically ChatGPT and Grammarly) for language editing and text refinement. The authors reviewed and edited all generated or refined content as needed and take full responsibility for the publication's content.
\bibliographystyle{IEEEtran}
\bibliography{refs} 

@IEEEtranBSTCTL{bstctl:nodash, CTLdash_repeated_names = "no", }

@article{benedetti2019parameterized,
  author  = {Benedetti, Marcello and Lloyd, Erika and Sack, Stefan and
             Fiorentini, Mattia},
  title   = {Parameterized Quantum Circuits as Machine Learning Models},
  journal = {Quantum Science and Technology},
  volume  = {4},
  number  = {4},
  pages   = {043001},
  year    = {2019},
  doi1     = {10.1088/2058-9565/ab4eb5}
}

@article{verteletskyi2019measurement,
  author  = {Verteletskyi, Vladyslav and Yen, Tzu-Ching and
             Izmaylov, Artur F.},
  title   = {Measurement Optimization in the Variational Quantum Eigensolver
             Using a Minimum Clique Cover},
  journal = {Journal of Chemical Physics},
  volume  = {152},
  number  = {12},
  pages   = {124114},
  year    = {2020},
  doi1     = {10.1063/1.5141458}
}

@inproceedings{resnet,
 author={Kaiming He and Xiangyu Zhang and Shaoqing Ren and Jian Sun},
 title={Deep Residual Learning for Image Recognition},
 booktitle={IEEE Conference on Computer Vision and Pattern Recognition (CVPR)}, year={2016}, pages={770--778},
 doi1={10.1109/CVPR.2016.90}, url1={https://arxiv.org/abs/1512.03385}
}

@inproceedings{quantumnas,
 author={Hanrui Wang and Yongshan Ding and Jiaqi Gu and Zirui Li and Yujun Lin and David Z. Pan and Frederic T. Chong and Song Han},
 title={{QuantumNAS}: Noise-Adaptive Search for Robust Quantum Circuits},
 booktitle={IEEE International Symposium on High-Performance Computer Architecture (HPCA)}, year={2022},
 doi1={10.1109/HPCA53966.2022.00057}, url1={https://arxiv.org/abs/2107.10845}
}

@misc{nrqnn,
 author={Muhammad Kashif and Muhammad Shafique},
 title={{NRQNN}: The Role of Observable Selection in Noise-Resilient Quantum Neural Networks},
 year={2025}, howpublished={arXiv:2502.12637}, url1={https://arxiv.org/abs/2502.12637}
}

@article{crawford,
 author={Ophelia Crawford and Barnaby van Straaten and Daochen Wang and Thomas Parks and Earl Campbell and Stephen Brierley},
 title={Efficient quantum measurement of Pauli operators in the presence of finite sampling error},
 journal={Quantum}, volume={5}, pages={385}, year={2021}, doi1={10.22331/q-2021-01-20-385}, url1={https://arxiv.org/abs/1908.06942}
}

@misc{dqn,
 author={Volodymyr Mnih and Koray Kavukcuoglu and David Silver and Alex Graves and Ioannis Antonoglou and Daan Wierstra and Martin Riedmiller},
 title={Playing Atari with Deep Reinforcement Learning}, year={2013}, howpublished={arXiv:1312.5602}, url1={https://arxiv.org/abs/1312.5602}
}

@article{mari2020transfer,
  author  = {Mari, Andrea and Bromley, Thomas R. and Izaac, Josh and
             Schuld, Maria and Killoran, Nathan},
  title   = {Transfer Learning in Hybrid Classical-Quantum Neural Networks},
  journal = {Quantum},
  volume  = {4},
  pages   = {340},
  year    = {2020},
  doi1     = {10.22331/q-2020-09-14-340}
}

@article{choudhary2025graph,
  title={Graph-Based Bayesian Optimization for Quantum Circuit Architecture Search with Uncertainty Calibrated Surrogates},
  author={Choudhary, Prashant Kumar and Innan, Nouhaila and Shafique, Muhammad and Singh, Rajeev},
  journal={arXiv preprint arXiv:2512.09586},
  year={2025}
}

@inproceedings{dutta2025qas,
  title={Qas-qtns: Curriculum reinforcement learning-driven quantum architecture search for quantum tensor networks},
  author={Dutta, Siddhant and Innan, Nouhaila and Yahia, Sadok Ben and Shafique, Muhammad},
  booktitle={2025 IEEE International Conference on Quantum Computing and Engineering (QCE)},
  volume={1},
  pages={1739--1747},
  year={2025},
  organization={IEEE}
}

@article{marchisio2026hybrid,
  title={Hybrid Quantum-Classical Neural Architecture Search},
  author={Marchisio, Alberto and Kashif, Muhammad and Innan, Nouhaila and Shafique, Muhammad},
  journal={arXiv preprint arXiv:2605.18345},
  year={2026}}

@inproceedings{martyniuk2024quantum,
  title={Quantum architecture search: a survey},
  author={Martyniuk, Darya and Jung, Johannes and Paschke, Adrian},
  booktitle={2024 IEEE International Conference on Quantum Computing and Engineering (QCE)},
  volume={1},
  pages={1695--1706},
  year={2024},
  organization={IEEE}
}

@article{zhang2022differentiable,
  title={Differentiable quantum architecture search},
  author={Zhang, Shi-Xin and Hsieh, Chang-Yu and Zhang, Shengyu and Yao, Hong},
  journal={Quantum Science \& Technology},
  volume={7},
  number={4},
  pages={045023},
  year={2022},
  publisher={IOP Publishing}
}

@inproceedings{wu2023quantumdarts,
  title={Quantumdarts: differentiable quantum architecture search for variational quantum algorithms},
  author={Wu, Wenjie and Yan, Ge and Lu, Xudong and Pan, Kaisen and Yan, Junchi},
  booktitle={International conference on machine learning},
  pages={37745--37764},
  year={2023},
  organization={PMLR}
}

@article{kundu2026tensorrl,
  title={TensorRL-QAS: Reinforcement learning with tensor networks for improved quantum architecture search},
  author={Kundu, Akash and Mangini, Stefano},
  journal={Advances in Neural Information Processing Systems},
  volume={38},
  pages={120896--120930},
  year={2026}
}

@article{Sun2026quantumarchitecture,
  doi1 = {10.22331/q-2026-02-03-1994},
  url1 = {https://doi1.org/10.22331/q-2026-02-03-1994},
  title = {Quantum {A}rchitecture {S}earch with {U}nsupervised {R}epresentation {L}earning},
  author = {Sun, Yize and Wu, Zixin and Tresp, Volker and Ma, Yunpu},
  journal = {{Quantum}},
  issn = {2521-327X},
  publisher = {{Verein zur F{\"{o}}rderung des Open Access Publizierens in den Quantenwissenschaften}},
  volume = {10},
  pages = {1994},
  month = feb,
  year = {2026}
}

@inproceedings{dai2024quantum,
  title={Quantum machine learning architecture search via deep reinforcement learning},
  author={Dai, Xin and Wei, Tzu-Chieh and Yoo, Shinjae and Chen, Samuel Yen-Chi},
  booktitle={2024 IEEE International Conference on Quantum Computing and Engineering (QCE)},
  volume={1},
  pages={1525--1534},
  year={2024},
  organization={IEEE}
}

@inproceedings{patel2024curriculum,
  title={Curriculum reinforcement learning for quantum architecture search under hardware errors},
  author={Patel, Yash J and Kundu, Akash and Ostaszewski, Mateusz and Bonet-Monroig, Xavier and Dunjko, Vedran and Danaci, Onur},
  booktitle={International Conference on Learning Representations},
  volume={2024},
  pages={32298--32329},
  year={2024}
}

@inproceedings{hopf2025improving,
  title={Improving figures of merit for quantum circuit compilation},
  author={Hopf, Patrick and Quetschlich, Nils and Schulz, Laura and Wille, Robert},
  booktitle={2025 Design, Automation \& Test in Europe Conference (DATE)},
  pages={1--7},
  year={2025},
  organization={IEEE}
}

@inproceedings{chen2025learning,
  title={Learning to measure quantum neural networks},
  author={Chen, Samuel Yen-Chi and Tseng, Huan-Hsin and Lin, Hsin-Yi and Yoo, Shinjae},
  booktitle={2025 IEEE International Conference on Acoustics, Speech, and Signal Processing Workshops (ICASSPW)},
  pages={1--5},
  year={2025},
  organization={IEEE}
}

@inproceedings{chen2025programming,
  title={Learning to program quantum measurements for machine learning},
  author={Chen, Samuel Yen-Chi and Tseng, Huan-Hsin and Lin, Hsin-Yi and Yoo, Shinjae},
  booktitle={2025 IEEE International Conference on Quantum Computing and Engineering (QCE)},
  volume={1},
  pages={1826--1836},
  year={2025},
  organization={IEEE}
}

@inproceedings{lin2025adaptive,
  title={Adaptive non-local observable on quantum neural networks},
  author={Lin, Hsin-Yi and Tseng, Huan-Hsin and Chen, Samuel Yen-Chi and Yoo, Shinjae},
  booktitle={2025 IEEE International Conference on Quantum Computing and Engineering (QCE)},
  volume={1},
  pages={1884--1893},
  year={2025},
  organization={IEEE}
}

@article{tseng2026diagonal,
  title={Diagonal Adaptive Non-local Observables on Quantum Neural Networks},
  author={Tseng, Huan-Hsin and Li, Yan and Lin, Hsin-Yi and Chen, Samuel Yen-Chi},
  journal={arXiv preprint arXiv:2605.15410},
  year={2026}
}

@article{kardashin2026measurement,
  title={On measurement-dependent variance in quantum neural networks},
  author={Kardashin, Andrey and Antipin, Konstantin},
  journal={arXiv preprint arXiv:2601.08029},
  year={2026}
}

@article{li2025resource,
  title={Resource-Optimized Grouping Shadow for Efficient Energy Estimation},
  author={Li, Min and Lin, Mao and Beach, Matthew JS},
  journal={Quantum},
  volume={9},
  pages={1694},
  year={2025},
  publisher={Verein zur F{\"o}rderung des Open Access Publizierens in den Quantenwissenschaften}
}

@article{gresch2025guaranteed,
  title={Guaranteed efficient energy estimation of quantum many-body Hamiltonians using ShadowGrouping},
  author={Gresch, Alexander and Kliesch, Martin},
  journal={Nature communications},
  volume={16},
  number={1},
  pages={689},
  year={2025},
  publisher={Nature Publishing Group UK London}
}

@article{huang2025sequence,
  title={Sequence-Model-Guided Measurement Selection for Quantum State Learning},
  author={Huang, Jiaxin and Zhu, Yan and Chiribella, Giulio and Wu, Ya-Dong},
  journal={arXiv preprint arXiv:2507.09891},
  year={2025}
}

@article{jorgensen2026variance,
  title={Variance reduction methods in the estimation of Pauli sums},
  author={J{\o}rgensen, S{\o}ren Fuglede and Barfknecht, Rafael Emilio and Ettenhuber, Patrick and Zinner, Nikolaj Thomas},
  journal={arXiv preprint arXiv:2603.20029},
  year={2026}
}

\end{document}